\documentclass[11pt,a4paper]{article}

\usepackage[T1]{fontenc}
\usepackage[utf8]{inputenc}
\usepackage{lmodern}
\usepackage{microtype}
\usepackage{amsmath,amssymb,amsthm,mathtools}
\usepackage{graphicx}
\usepackage{booktabs}
\usepackage{enumitem}
\usepackage[margin=2.6cm]{geometry}
\usepackage[authoryear,round]{natbib}
\usepackage{xcolor}
\usepackage[colorlinks=true,linkcolor=blue!55!black,citecolor=blue!55!black,urlcolor=blue!55!black]{hyperref}
\hypersetup{
  pdftitle={Label symmetry, canonical parametrization and the homoscedastic restriction in two-component Gaussian mixtures},
  pdfauthor={P\^amella Bezerra Cavalcanti Teixeira, \^Anttony Teixeira de Oliveira, Felipe Ricardo Santos de Gusm\~ao},
  pdfkeywords={Canonical parametrization, Finite mixture, Fisher information, Identifiability, Kullback-Leibler projection, Label switching, Unbounded likelihood}
}

\newtheorem{theorem}{Theorem}
\newtheorem{proposition}{Proposition}
\newtheorem{lemma}{Lemma}

\theoremstyle{definition}
\newtheorem{definition}{Definition}
\newtheorem{example}{Example}
\theoremstyle{remark}
\newtheorem{remark}{Remark}

\newcommand{\R}{\mathbb{R}}
\newcommand{\E}{\mathbb{E}}
\newcommand{\dd}{\,\mathrm{d}}
\newcommand{\KL}{\mathrm{KL}}


\title{Label symmetry, canonical parametrization and the homoscedastic restriction in two-component Gaussian mixtures}

\author{%
P\^amella Bezerra Cavalcanti Teixeira\thanks{Corresponding author: \texttt{pamellateixeira@gmail.com}}\\[2pt]
{\small Centro de Ci\^encias Computacionais (C3)}\\
{\small Universidade Federal do Rio Grande (FURG), Rio Grande, RS, Brazil}
\and
\^Anttony Teixeira de Oliveira\\[2pt]
{\small Instituto de Matem\'atica, Estat\'istica e F\'isica (IMEF)}\\
{\small Universidade Federal do Rio Grande (FURG), Rio Grande, RS, Brazil}
\and
Felipe Ricardo Santos de Gusm\~ao\\[2pt]
{\small Instituto de Matem\'atica, Estat\'istica e F\'isica (IMEF)}\\
{\small Universidade Federal do Rio Grande (FURG), Rio Grande, RS, Brazil}
}

\date{December 2026}

\begin{document}
\maketitle

\begin{abstract}
The two-component Gaussian mixture is sometimes described as non-identifiable, and a common variance is sometimes presented as a remedy. We show that both statements conflate distinct phenomena: a common variance changes the likelihood and the approximation target, while preserving label symmetry. Using a linear-independence lemma for polynomial multiples of Gaussian densities, we prove that the family is identifiable up to label switching off an explicit degenerate set. The usual ordering $\mu_1<\mu_2$ is not a fundamental domain for the label swap, whereas the lexicographic order on (mean, variance) is. The Fisher information is positive definite at every non-degenerate point, with or without equal variances. What the homoscedastic restriction does repair is the likelihood: the heteroscedastic log-likelihood is unbounded for every sample, whereas the homoscedastic one is bounded if and only if the sample has at least three distinct values, and then its supremum is attained. Our main results concern the choice of a common variance by $L_2$ projection with weights and means held fixed. The discrepancy has a closed form and finitely many minimizers. When the means coincide, the minimizer is unique, lies between the component variances and solves an explicit equation weighted by the mixing proportions; when the means separate, the same holds asymptotically with the squared proportions, renormalized, as weights, and the minimizer converges to this limit at an explicit exponential rate. In between, minimizers can fall outside the variance range, and a computer-assisted example exhibits two competing local minima whose values cross as the mixing proportion varies, so that no continuous selection of the minimizer exists. Finally, the population target of the homoscedastic maximum likelihood estimator is a Kullback--Leibler projection of the whole parameter, whose existence we prove, rather than the variance-only projection; a reproducible simulation study illustrates both effects.
\end{abstract}



%=====================================================================
\section{Introduction}\label{sec:intro}

For $0<p<1$, means $\mu_1,\mu_2\in\R$ and variances $\sigma_1^2,\sigma_2^2>0$, consider
\begin{equation}\label{eq:mix}
f(x;\theta)=p\,\varphi(x;\mu_1,\sigma_1^2)+(1-p)\,\varphi(x;\mu_2,\sigma_2^2),\qquad \theta=(p,\mu_1,\sigma_1^2,\mu_2,\sigma_2^2),
\end{equation}
where $\varphi(x;\mu,s)=(2\pi s)^{-1/2}\exp\{-(x-\mu)^2/(2s)\}$ is the normal density with mean $\mu$ and \emph{variance} $s$. The model \eqref{eq:mix} can represent both unimodal and bimodal densities, is a standard parametric model for bimodality and is used across the applied sciences \citep{mclachlan2000,fruhwirth2006}. Throughout, $p$ denotes the mixing proportion and $\pi$ the circle constant.

Two informal statements about \eqref{eq:mix} are common: that the model is ``non-identifiable'', and that imposing $\sigma_1^2=\sigma_2^2$ ``restores identifiability''. Both are imprecise. Since \citet{teicher1963} and \citet{yakowitz1968}, finite Gaussian mixtures are known to be identifiable up to a relabelling of components; the invariance $f(\cdot;\theta)=f(\cdot;\tau\theta)$ under the label swap $\tau$ is a symmetry of the parametrization, not a loss of information about the distribution. The equal-variance restriction does not remove that symmetry either. What it does change is the global geometry of the likelihood: the heteroscedastic likelihood is unbounded \citep{kiefer1956,day1969}, so a global maximum likelihood estimator does not exist, while constrained versions behave well \citep{hathaway1985}. Finally, when the data are heteroscedastic, imposing a common variance replaces the target of inference. \citet{basford1985} gave an example in which a homoscedastic normal mixture fitted in the presence of some heteroscedasticity changes the estimated mixing proportions considerably, and hence the resulting classification. The question of \emph{which} common variance should represent a heteroscedastic mixture is a projection problem whose answer depends on the discrepancy; this question is the main subject of the paper.

This paper turns these observations into precise statements with complete proofs and separates the three issues.
\begin{enumerate}[label=(\roman*),leftmargin=*]
\item \emph{Identifiability and canonical parametrization} (\S\ref{sec:ident}). A linear-independence lemma for polynomial multiples of Gaussian densities (Lemma~\ref{lem:indep}) gives, in one stroke, identifiability up to label switching, an exact description of the degenerate fibres, and positive definiteness of the Fisher information at every non-degenerate point, with and without the equal-variance restriction (Theorem~\ref{thm:ident}, Proposition~\ref{prop:fisher}). We point out that the frequently used ordered space $\{\mu_1<\mu_2\}$ omits all scale mixtures and is therefore not a fundamental domain for $\tau$, whereas the lexicographic order on (mean, variance) is.
\item \emph{What the homoscedastic restriction repairs} (\S\ref{sec:lik}). The heteroscedastic log-likelihood is unbounded for every sample; the homoscedastic one is bounded if and only if the sample contains at least three distinct values, and then its supremum is attained, both on the parameter space including zero mixing proportions and on the original space with $0<p<1$ (Theorem~\ref{thm:lik}). The population analogue, existence of the Kullback--Leibler projection of any two-component mixture onto the homoscedastic family, is Proposition~\ref{prop:klproj}.
\item \emph{Choice of a common variance} (\S\ref{sec:l2}). For the $L_2$ discrepancy between a heteroscedastic mixture and its homoscedastic counterpart with the same weights and means, we derive a closed form, prove existence and finiteness of minimizers (Theorem~\ref{thm:l2exist}), obtain uniqueness, explicit characterization and a variance-sandwich property in the coincident-means and well-separated regimes (Theorem~\ref{thm:regimes}), and show by explicit examples, one of them certified by a computer-assisted argument (Proposition~\ref{prop:tie}), that none of these properties holds in general (\S\ref{sec:patho}). The change of weights between the two regimes, from the mixing proportions to their renormalized squares, with the rate of Theorem~\ref{thm:regimes}(b), is the main new result.
\end{enumerate}
Section~\ref{sec:klvsl2} explains why the population target of the homoscedastic maximum likelihood estimator is not the $L_2$ variance projection but a Kullback--Leibler projection of the entire parameter, and separates the effect of the discrepancy from that of freeing the weights and means; \S\ref{sec:sim} reports a reproducible simulation study. All numbers in the paper are produced by the code distributed with it.

\paragraph{Notation.} Write $\xi=(\mu,s)$ for a component parameter in $\Xi=\R\times(0,\infty)$, $\varphi_\xi=\varphi(\cdot;\mu,s)$, $w_1=p$, $w_2=1-p$, and $\Theta=(0,1)\times\Xi\times\Xi$. The mixing measure of $\theta=(p,\xi_1,\xi_2)$ is $G_\theta=p\delta_{\xi_1}+(1-p)\delta_{\xi_2}$. We use the label swap $\tau(p,\xi_1,\xi_2)=(1-p,\xi_2,\xi_1)$ and the Gaussian product identity
\begin{equation}\label{eq:product}
\int_\R \varphi(x;a,s)\,\varphi(x;b,t)\dd x=\varphi(a-b;0,s+t),\qquad a,b\in\R,\ s,t>0,
\end{equation}
which follows from the convolution of two normal densities. For brevity let $g(d,s)=\varphi(d;0,s)$.

%=====================================================================
\section{Identifiability, label symmetry and canonical parametrization}\label{sec:ident}

\begin{definition}\label{def:ident}
A parametrized family $\{f(\cdot;\theta):\theta\in T\}$ is \emph{identifiable on $T$} if $f(\cdot;\theta)=f(\cdot;\theta')$ almost everywhere implies $\theta=\theta'$. A mixture family is \emph{identifiable up to label switching} on $T$ if $f(\cdot;\theta)=f(\cdot;\theta')$ almost everywhere implies $G_\theta=G_{\theta'}$.
\end{definition}

The following lemma is the only analytic input of this section. It is a polynomial extension of the tail argument of \citet{teicher1963}.

\begin{lemma}\label{lem:indep}
Let $\xi_1,\dots,\xi_K\in\Xi$ be pairwise distinct and let $P_1,\dots,P_K$ be real polynomials. If $\sum_{k=1}^K P_k(x)\varphi_{\xi_k}(x)=0$ for almost every $x\in\R$, then $P_1=\dots=P_K=0$.
\end{lemma}

\begin{proof}
The left-hand side is continuous, so the identity holds for every $x$. Suppose that the set $J=\{k:P_k\neq0\}$ is non-empty. Among $\{\xi_k=(\mu_k,s_k):k\in J\}$ choose $k^\ast$ with the largest variance and, among those, the largest mean; by distinctness $k^\ast$ is unique. For $k\in J\setminus\{k^\ast\}$,
\[
\log\frac{\varphi_{\xi_k}(x)}{\varphi_{\xi_{k^\ast}}(x)}
=-\frac{x^2}{2}\Bigl(\frac1{s_k}-\frac1{s_{k^\ast}}\Bigr)+x\Bigl(\frac{\mu_k}{s_k}-\frac{\mu_{k^\ast}}{s_{k^\ast}}\Bigr)+c_k ,
\]
which tends to $-\infty$ as $x\to+\infty$ at least linearly in $x$: quadratically if $s_k<s_{k^\ast}$, and linearly with slope $(\mu_k-\mu_{k^\ast})/s_{k^\ast}<0$ if $s_k=s_{k^\ast}$. As $P_{k^\ast}$ has finitely many zeros, for large $x$ we have $|P_k(x)/P_{k^\ast}(x)|\le Cx^m$ for some $C,m$, so $P_k\varphi_{\xi_k}/(P_{k^\ast}\varphi_{\xi_{k^\ast}})\to0$. Dividing the identity by $P_{k^\ast}(x)\varphi_{\xi_{k^\ast}}(x)$ gives $1+o(1)=0$ as $x\to+\infty$, a contradiction.
\end{proof}

Let $\Theta_0=\{\theta\in\Theta:\xi_1\neq\xi_2\}$ be the set of non-degenerate parameters and let $\prec$ denote the lexicographic order on $\Xi$: $(\mu,s)\prec(\mu',s')$ if $\mu<\mu'$, or $\mu=\mu'$ and $s<s'$. Define the canonical set $\Theta_{\mathrm{can}}=\{\theta\in\Theta:\xi_1\prec\xi_2\}\subset\Theta_0$.

\begin{theorem}\label{thm:ident}
\begin{enumerate}[label=(\alph*)]
\item $f(\cdot;\tau\theta)=f(\cdot;\theta)$ for every $\theta\in\Theta$.
\item For $\theta,\theta'\in\Theta_0$, $f(\cdot;\theta)=f(\cdot;\theta')$ almost everywhere if and only if $\theta'\in\{\theta,\tau\theta\}$. In particular the family is identifiable up to label switching on $\Theta_0$.
\item $\Theta_{\mathrm{can}}$ contains exactly one point of each orbit $\{\theta,\tau\theta\}$, $\theta\in\Theta_0$, and $\theta\mapsto f(\cdot;\theta)$ is injective on $\Theta_{\mathrm{can}}$ with the same image as on $\Theta_0$.
\item If $\theta\notin\Theta_0$, that is $\xi_1=\xi_2=\xi$, then $f(\cdot;\theta)=\varphi_\xi$ for every $p\in(0,1)$, and $\{\theta'\in\Theta:f(\cdot;\theta')=\varphi_\xi\}=\{(p,\xi,\xi):0<p<1\}$. No non-degenerate parameter produces a single normal density.
\end{enumerate}
\end{theorem}

\begin{proof}
Part (a) is commutativity of the sum in \eqref{eq:mix}. For (b) and (d), suppose $f(\cdot;\theta)=f(\cdot;\theta')$ a.e. Then $\int\varphi_\zeta\dd(G_\theta-G_{\theta'})(\zeta)=0$ a.e., which is a finite sum $\sum_k c_k\varphi_{\zeta_k}$ over the distinct atoms $\zeta_k$ of $G_\theta$ and $G_{\theta'}$, with $c_k=G_\theta(\{\zeta_k\})-G_{\theta'}(\{\zeta_k\})$. Lemma~\ref{lem:indep} with constant polynomials gives $c_k=0$ for all $k$, that is $G_\theta=G_{\theta'}$. If $\theta,\theta'\in\Theta_0$, both measures have exactly two atoms with positive masses; equality of the measures forces $\{\xi_1',\xi_2'\}=\{\xi_1,\xi_2\}$ with matching masses, so $\theta'=\theta$ or $\theta'=\tau\theta$; the converse is (a). If $\xi_1=\xi_2=\xi$, then $G_\theta=\delta_\xi$; a parameter $\theta'$ with the same density has $G_{\theta'}=\delta_\xi$, which is impossible for $\theta'\in\Theta_0$ and forces $\xi_1'=\xi_2'=\xi$ otherwise. For (c), $\prec$ is a strict total order on $\Xi$, so for $\xi_1\neq\xi_2$ exactly one of $\theta,\tau\theta$ has $\xi_1\prec\xi_2$; injectivity follows from (b) because $\theta$ and $\tau\theta$ cannot both lie in $\Theta_{\mathrm{can}}$.
\end{proof}

\begin{remark}\label{rem:order}
The ordered set $\{\theta\in\Theta:\mu_1<\mu_2\}$, which is often used to remove label switching, is a proper subset of $\Theta_{\mathrm{can}}$: it omits every scale mixture $\mu_1=\mu_2$, $\sigma_1^2\neq\sigma_2^2$. Such densities are genuine non-Gaussian members of the family. They are symmetric and unimodal and, writing $s_j=\sigma_j^2$, have excess kurtosis $3\,\mathrm{Var}_w(s)/(\E_w s)^2>0$ whenever the component variances differ, where $\E_w$ and $\mathrm{Var}_w$ are taken with respect to the weights $(p,1-p)$. They are not heavy-tailed in the usual probabilistic sense: their moment generating function is finite on the whole real line. By Theorem~\ref{thm:ident}(b) they are not representable with $\mu_1<\mu_2$. The ordering by means alone is therefore not a fundamental domain for $\tau$. It suffices for the homoscedastic subfamily, where $\mu_1=\mu_2$ gives a degenerate parameter. Note that $\Theta_{\mathrm{can}}$ is a fundamental domain in the set-theoretic sense only: the canonical labelling switches abruptly when $\mu_1-\mu_2$ changes sign with $\sigma_1^2\neq\sigma_2^2$, so it is not a continuous global chart.
\end{remark}

\begin{figure}[t]
\centering
\includegraphics[width=0.72\textwidth]{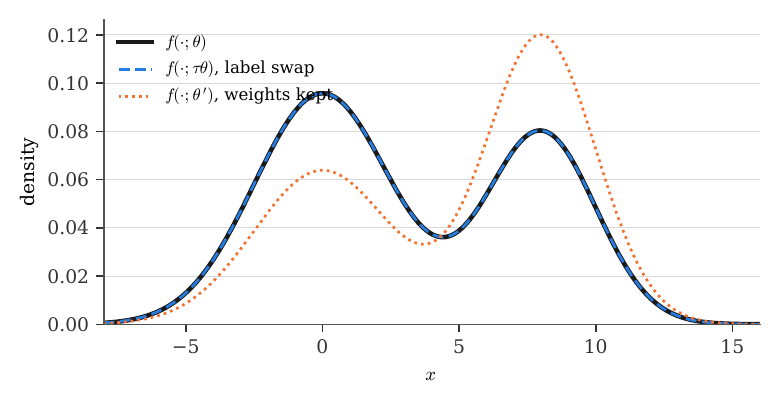}
\caption{Label symmetry for $\theta=(0.4,\,8,\,4,\,0,\,6.25)$ in the order $(p,\mu_1,\sigma_1^2,\mu_2,\sigma_2^2)$. The label swap $\tau\theta=(0.6,\,0,\,6.25,\,8,\,4)$ reproduces $f(\cdot;\theta)$ exactly (dashed). The parameter $\theta'=(0.4,\,0,\,6.25,\,8,\,4)$, obtained by exchanging means and variances but not weights, is not in the orbit of $\theta$ and yields a different density (dotted).}\label{fig:swap}
\end{figure}

Figure~\ref{fig:swap} illustrates parts (a) and (b). The label swap $\tau$ exchanges the weights together with the component parameters. Because the weights are unequal, exchanging only the means and variances while keeping the weights in place gives a different density, as Theorem~\ref{thm:ident}(b) predicts; with equal weights this operation would coincide with the label swap. Here the two densities differ by up to $0.040$ in supremum norm.

The homoscedastic subfamily is
\begin{equation}\label{eq:homo}
f_h(x;\eta)=p\,\varphi(x;\mu_1,v)+(1-p)\,\varphi(x;\mu_2,v),\qquad \eta=(p,\mu_1,\mu_2,v)\in\Theta_h=(0,1)\times\R^2\times(0,\infty).
\end{equation}
By Theorem~\ref{thm:ident} it is identifiable on $\Theta_h^{\uparrow}=\{\eta\in\Theta_h:\mu_1<\mu_2\}$. It is identifiable for the same reason as the full family, namely Lemma~\ref{lem:indep}. The restriction adds no identification power; it only removes one parameter.

\begin{proposition}\label{prop:fisher}
Let $I(\theta)=\E_\theta\{\nabla_\theta\log f(X;\theta)\,\nabla_\theta\log f(X;\theta)^{\top}\}$.
\begin{enumerate}[label=(\alph*)]
\item For every $\theta\in\Theta$ all entries of $I(\theta)$ are finite. $I(\theta)$ is positive definite if and only if $\theta\in\Theta_0$.
\item For the homoscedastic family \eqref{eq:homo}, the $4\times4$ information matrix $I_h(\eta)$ is positive definite if and only if $\mu_1\neq\mu_2$.
\end{enumerate}
\end{proposition}

\begin{proof}
Write $\partial$ for derivatives with respect to the parameters. With $z_j=x-\mu_j$,
\[
\partial_p f=\varphi_{\xi_1}-\varphi_{\xi_2},\quad
\partial_{\mu_j}f=w_j\frac{z_j}{s_j}\varphi_{\xi_j},\quad
\partial_{s_j}f=w_j\Bigl(\frac{z_j^2}{2s_j^2}-\frac1{2s_j}\Bigr)\varphi_{\xi_j},
\]
so every component of $\nabla f$ has the form $\sum_j R_j\varphi_{\xi_j}$ with polynomials $R_j$ of degree at most two. Since $w_j\varphi_{\xi_j}\le f$, each score component is bounded in absolute value by a polynomial in $x$, and Gaussian mixtures have moments of all orders, so $I(\theta)$ is finite. For $a\in\R^5$, $a^{\top}I(\theta)a=\E_\theta\{(a^{\top}\nabla f/f)^2\}$ vanishes if and only if $a^{\top}\nabla f=0$ almost everywhere. We have $a^{\top}\nabla f=P_1\varphi_{\xi_1}+P_2\varphi_{\xi_2}$ with
\[
P_j(x)=(-1)^{j+1}a_p+w_j\Bigl\{a_{\mu_j}\frac{z_j}{s_j}+a_{s_j}\Bigl(\frac{z_j^2}{2s_j^2}-\frac1{2s_j}\Bigr)\Bigr\}.
\]
If $\xi_1\neq\xi_2$, Lemma~\ref{lem:indep} gives $P_1=P_2=0$. The coefficient of $x^2$ gives $a_{s_j}=0$, then the coefficient of $x$ gives $a_{\mu_j}=0$, and the constant gives $a_p=0$; hence $I(\theta)$ is positive definite. If $\xi_1=\xi_2$ then $\partial_p f\equiv0$ and $I(\theta)$ is singular. Part (b) is identical, with $a_{s_1}=a_{s_2}$ replaced by a single coefficient $a_v$; the two components are distinct exactly when $\mu_1\neq\mu_2$.
\end{proof}

\begin{remark}\label{rem:heat}
Proposition~\ref{prop:fisher} shows that the equal-variance restriction does not create local regularity: both families have non-singular information at every non-degenerate point. The proposition gives no lower bound on the smallest eigenvalue of $I(\theta)$ that is uniform as $\theta$ approaches $\Theta\setminus\Theta_0$. The difficulties of estimation for \eqref{eq:mix} are located elsewhere: near the degenerate set $\Theta\setminus\Theta_0$ and the boundary $p\in\{0,1\}$, where convergence rates of the mixing measure deteriorate \citep{chen1995,nguyen2013,heinrich2018}, and in the global geometry of the likelihood (\S\ref{sec:lik}). For location-scale Gaussian mixtures the heat equation $\partial_s\varphi(x;\mu,s)=\tfrac12\partial_\mu^2\varphi(x;\mu,s)$ creates additional linear dependences between derivatives at merging components. This makes the location--scale family only weakly identifiable in the sense of \citet{ho2016}, with slower convergence rates for the mixing measure when components merge. That is a statement about neighbourhoods of degenerate points, not about label switching.
\end{remark}

%=====================================================================
\section{What the homoscedastic restriction repairs: the likelihood}\label{sec:lik}

Let $x_1,\dots,x_n$ be observations and $\ell_n(\theta)=\sum_{i=1}^n\log f(x_i;\theta)$, $\ell_n^h(\eta)=\sum_{i=1}^n\log f_h(x_i;\eta)$. Let $\bar\Theta_h=[0,1]\times\R^2\times(0,\infty)$ be the homoscedastic space with the one-component boundary $p\in\{0,1\}$ included.

\begin{theorem}\label{thm:lik}
\begin{enumerate}[label=(\alph*)]
\item For every sample, $\sup_{\theta\in\Theta}\ell_n(\theta)=+\infty$. The supremum is approached along paths with $\min(\sigma_1^2,\sigma_2^2)\to0$ that remain in $\Theta_{\mathrm{can}}$.
\item $\sup_{\eta\in\Theta_h}\ell_n^h(\eta)<\infty$ if and only if $\{x_1,\dots,x_n\}$ contains at least three distinct values.
\item If $\{x_1,\dots,x_n\}$ contains at least three distinct values, $\ell_n^h$ attains its supremum over $\bar\Theta_h$, $\sup_{\bar\Theta_h}\ell_n^h=\sup_{\Theta_h}\ell_n^h$, and this supremum is also attained at a point of $\Theta_h$.
\end{enumerate}
\end{theorem}

\begin{proof}
(a) Take $p=1/2$, $\mu_1=x_1$, $\sigma_1^2=\varepsilon$, and $(\mu_2,\sigma_2^2)=(\max_i x_i+1,1)$, so that $\theta_\varepsilon\in\Theta_{\mathrm{can}}$ when $\varepsilon<1$. Then $f(x_1;\theta_\varepsilon)\ge\frac12(2\pi\varepsilon)^{-1/2}$ and $f(x_i;\theta_\varepsilon)\ge\frac12\varphi(x_i;\mu_2,1)>0$ for all $i$, whence $\ell_n(\theta_\varepsilon)\ge-\frac12\log(2\pi\varepsilon)+c\to\infty$ as $\varepsilon\downarrow0$, with $c$ free of $\varepsilon$.

(b) If the sample takes at most two distinct values $a,b$ (possibly $a=b$), let $\eta_v=(1/2,a,b,v)$. Each $x_i$ equals $a$ or $b$, so $f_h(x_i;\eta_v)\ge\frac12(2\pi v)^{-1/2}$ and $\ell_n^h(\eta_v)\to\infty$ as $v\downarrow0$. Conversely, let the distinct values have minimal spacing $\delta>0$. An open interval of length $\delta$ contains at most one of them, so for every $(\mu_1,\mu_2)$ some sample point $x_{i_0}$ satisfies $\min_j|x_{i_0}-\mu_j|\ge\delta/2$. Since $f_h(x;\eta)\le(2\pi v)^{-1/2}\exp\{-\min_j(x-\mu_j)^2/(2v)\}$,
\begin{equation}\label{eq:hbound}
\ell_n^h(\eta)\le h(v):=-\frac n2\log(2\pi v)-\frac{\delta^2}{8v}\qquad(\eta\in\Theta_h),
\end{equation}
and $h$ is bounded above on $(0,\infty)$.

(c) The bound \eqref{eq:hbound} holds on $\bar\Theta_h$ as well. Fix $\eta_0\in\Theta_h$. Because $h(v)\to-\infty$ as $v\downarrow0$ and as $v\to\infty$, there are $0<a<b<\infty$ with $\ell_n^h(\eta)<\ell_n^h(\eta_0)$ whenever $v\notin[a,b]$. On $K=[0,1]\times[-\infty,\infty]^2\times[a,b]$, set $\varphi(x;\pm\infty,v)=0$. Then $(p,\mu_1,\mu_2,v)\mapsto f_h(x_i;\cdot)$ is continuous on the compact set $K$, because $\sup_{v\in[a,b]}\varphi(x_i;\mu,v)\to0$ as $|\mu|\to\infty$. Hence $\ell_n^h$ is continuous from $K$ into $[-\infty,\infty)$ and attains its maximum at some $\kappa^\ast\in K$ with $\ell_n^h(\kappa^\ast)\ge\ell_n^h(\eta_0)>-\infty$. If one mean in $\kappa^\ast$ is infinite, the other is finite, say $\mu_k$, and $f_h(\cdot;\kappa^\ast)=w_k\varphi(\cdot;\mu_k,v)\le\varphi(\cdot;\mu_k,v)$. Moving all the weight to component $k$ gives a point of $\bar\Theta_h$ whose log-likelihood is at least $\ell_n^h(\kappa^\ast)$. Thus the maximum over $K$, hence over $\bar\Theta_h$, is attained in $\bar\Theta_h$. Finally, $\ell_n^h$ is continuous on $\bar\Theta_h$ and $\Theta_h$ is dense in it, so the two suprema coincide. If a maximizer has $p\in\{0,1\}$, its density is a single normal $\varphi(\cdot;\mu_k,v)$, which is also the density of $(1/2,\mu_k,\mu_k,v)\in\Theta_h$; hence the supremum is attained in $\Theta_h$.
\end{proof}

\begin{remark}\label{rem:lik}
Part (c) does not assert that the maximizer has two distinct components; a one-component fit, equivalently a point with $\mu_1=\mu_2$, may maximize the likelihood, and this is the familiar boundary issue behind non-standard tests of homogeneity. The argument extends verbatim to $K$ components with a common variance: the likelihood is bounded if and only if the sample has at least $K+1$ distinct values. Consistency of the constrained global maximizer when the data come from the homoscedastic family follows from the general theory of constrained normal mixtures \citep{hathaway1985}, the case of equal variances corresponding to the boundary value of his ratio constraint, together with identifiability up to label switching \citep{redner1981}. Other ways of restoring a well-posed likelihood without forcing equal variances are the ratio constraint itself and penalization of small variances \citep{chen2008}.
\end{remark}

The population counterpart of Theorem~\ref{thm:lik}(c) governs the behaviour of the homoscedastic estimator when the data are heteroscedastic. Let $\KL(f\,\|\,g)=\int f\log(f/g)$.

\begin{proposition}\label{prop:klproj}
Let $f=f(\cdot;\theta)$ for some $\theta\in\Theta$. Then $\eta\mapsto\KL\{f\,\|\,f_h(\cdot;\eta)\}$ attains its infimum over $\bar\Theta_h$, the infimum is also attained in $\Theta_h$, and every minimizer has common variance in a compact interval $[a,b]\subset(0,\infty)$ that depends only on $f$.
\end{proposition}

\begin{proof}
Let $X\sim f$ and $L(\eta)=\E\log f_h(X;\eta)$; minimizing $\KL$ is maximizing $L$, and $L$ is finite on $\bar\Theta_h$ because $\log f_h(x;\eta)$ is bounded above by $-\frac12\log(2\pi v)$ and below by a quadratic in $x$. Let $D(\mu_1,\mu_2)=\E\min_j(X-\mu_j)^2$. $D$ is continuous and strictly positive because $X$ has a density. It tends to $\infty$ if both means diverge, and its $\liminf$ is at least $\mathrm{var}(X)>0$ if one mean diverges. Hence $D_0=\inf D>0$: a minimizing sequence either has a bounded subsequence, whose limit point gives a positive value by continuity, or has a diverging coordinate, along which the $\liminf$ is positive. Thus, as in \eqref{eq:hbound}, $L(\eta)\le-\frac12\log(2\pi v)-D_0/(2v)$. Therefore maximizing sequences have $v$ in a compact $[a,b]\subset(0,\infty)$. On $K=[0,1]\times[-\infty,\infty]^2\times[a,b]$, $\log f_h(X;\cdot)$ is continuous and bounded above by $-\frac12\log(2\pi a)$, so $L$ is upper semicontinuous by Fatou's lemma and attains its maximum on $K$. The reduction of infinite means to the boundary $p\in\{0,1\}$, and from the boundary to $\Theta_h$, is as in Theorem~\ref{thm:lik}(c). The set of minimizers need not be compact: on the boundary $p\in\{0,1\}$ the mean of the empty component is arbitrary.
\end{proof}

We call any maximizer $\eta^{\mathrm{KL}}$ of $L$ a \emph{KL projection} of $f$. Proposition~\ref{prop:klproj} asserts existence only. Uniqueness is not claimed, and even a unique projection has two labelled representatives; the natural target is therefore the set of projected densities, or the corresponding mixing measures. We do not prove consistency of the homoscedastic maximum likelihood estimator under misspecification. Under conditions that give a uniform law of large numbers for $\log f_h(x;\eta)$ on the compactification $K$ used in the proof, global maximizers of $\ell_n^h$ approach the set of KL projections in the topology of $K$, by the argument of \citet{redner1981} adapted to misspecification as in \citet{white1982}. Convergence of the canonical representative to a single point requires, in addition, that the projection be unique as a mixing measure and well separated from other near-maximizers. Section~\ref{sec:sim} checks the behaviour of multistart EM numerically.

%=====================================================================
\section{Choice of a common variance by \texorpdfstring{$L_2$}{L2} projection}\label{sec:l2}

A natural way to replace a heteroscedastic mixture by a homoscedastic one keeps the weights and means and chooses the common variance to minimize a discrepancy. Fix $\theta=(p,\mu_1,s_1,\mu_2,s_2)$ with $\Delta=\mu_2-\mu_1\ge0$, let $f_v=f_h(\cdot;p,\mu_1,\mu_2,v)$ and
\begin{equation}\label{eq:Q}
Q(v)=\int_\R\{f(x;\theta)-f_v(x)\}^2\dd x,\qquad v>0.
\end{equation}
The $L_2$ distance is attractive for Gaussian mixtures because all integrals are explicit \citep{scott2001}. By \eqref{eq:product}, $Q(v)=A-2B(v)+C(v)$ with
\begin{align*}
A&=w_1^2g(0,2s_1)+w_2^2g(0,2s_2)+2w_1w_2\,g(\Delta,s_1+s_2),\\
B(v)&=w_1^2g(0,s_1+v)+w_2^2g(0,s_2+v)+w_1w_2\{g(\Delta,s_1+v)+g(\Delta,s_2+v)\},\\
C(v)&=(w_1^2+w_2^2)\,g(0,2v)+2w_1w_2\,g(\Delta,2v).
\end{align*}

\begin{theorem}\label{thm:l2exist}
\begin{enumerate}[label=(\alph*)]
\item $Q$ is real analytic on $(0,\infty)$, $Q(v)\to\infty$ as $v\downarrow0$, and $Q(v)\to A=\|f(\cdot;\theta)\|_2^2$ as $v\to\infty$, with $Q(v)<A$ for all sufficiently large $v$.
\item The set $V^\ast$ of global minimizers of $Q$ is non-empty, finite and contained in $(0,\infty)$.
\item $\min Q=0$ if and only if $s_1=s_2$, in which case $V^\ast=\{s_1\}$.
\end{enumerate}
\end{theorem}

\begin{proof}
(a) Analyticity is clear from the closed form. As $v\downarrow0$, $C(v)\ge(w_1^2+w_2^2)(4\pi v)^{-1/2}\to\infty$, while $0\le B(v)\le\{2\pi\min(s_1,s_2)\}^{-1/2}$. As $v\to\infty$ every term of $B$ and $C$ tends to zero. Moreover $\sqrt v\,g(d,cv+s)\to(2\pi c)^{-1/2}$ for fixed $d,s$ and $c>0$, and $\sum_{j,k}w_jw_k=1$, so
\[
\sqrt v\,\{C(v)-2B(v)\}\to(4\pi)^{-1/2}-2(2\pi)^{-1/2}=\pi^{-1/2}\bigl(\tfrac12-\sqrt2\bigr)<0 .
\]
(b) Pick $v_1$ with $Q(v_1)<A$. By (a) there are $0<a<b$ such that $Q>Q(v_1)$ on $(0,a]\cup[b,\infty)$, so $Q$ attains its global minimum on $[a,b]$ and $V^\ast\subset[a,b]$. Every point of $V^\ast$ is a zero of $Q'$, which is real analytic and not identically zero because $Q$ is not constant. Its zeros are therefore isolated, and a compact set of isolated points is finite.
(c) $Q(v)=0$ if and only if $f(\cdot;\theta)=f_v$ almost everywhere. If $\Delta>0$, both parameters are non-degenerate and Theorem~\ref{thm:ident}(b) forces $s_1=s_2=v$, because $\tau$ would require $\mu_1=\mu_2$. If $\Delta=0$, $f_v$ is a single normal density, and Theorem~\ref{thm:ident}(d) forces $\xi_1=\xi_2$, that is, $s_1=s_2=v$.
\end{proof}

Uniqueness and localization of the minimizer hold in two limiting regimes. For weights $(\omega_1,\omega_2)$ in the unit simplex define
\begin{equation}\label{eq:Hfun}
H_\omega(v)=\sum_{j=1}^2\omega_j\Bigl(\frac{2v}{s_j+v}\Bigr)^{3/2},\qquad v>0 .
\end{equation}
Each summand is strictly increasing, $H_\omega(0+)=0$, $H_\omega(\infty)=2^{3/2}>1$, and $H_\omega(\min_j s_j)\le1\le H_\omega(\max_j s_j)$, with strict inequalities when $s_1\neq s_2$ and $\omega_1\omega_2>0$. Hence $H_\omega(v)=1$ has a unique root $v_\omega\in[\min_j s_j,\max_j s_j]$, interior when $s_1\neq s_2$ and $\omega_1\omega_2>0$.

\begin{theorem}\label{thm:regimes}
Let $w=(p,1-p)$ and $\bar w=(p^2,(1-p)^2)/\{p^2+(1-p)^2\}$.
\begin{enumerate}[label=(\alph*)]
\item \emph{Coincident means.} If $\Delta=0$, $Q$ is strictly decreasing on $(0,v_0]$ and strictly increasing on $[v_0,\infty)$, where $v_0=v_w$. In particular $V^\ast=\{v_0\}\subset[\min_j s_j,\max_j s_j]$.
\item \emph{Separated means.} Let $Q_\infty(v)=\sum_jw_j^2\,\|\varphi(\cdot;0,s_j)-\varphi(\cdot;0,v)\|_2^2$. Then, writing $Q=Q_\Delta$,
\begin{equation}\label{eq:unif}
\sup_{v>0}|Q_\Delta(v)-Q_\infty(v)|\le\frac{4\,w_1w_2}{\Delta\sqrt{2\pi e}}\le\frac{1}{\Delta\sqrt{2\pi e}} .
\end{equation}
$Q_\infty$ has the unique minimizer $v_\infty=v_{\bar w}\in[\min_j s_j,\max_j s_j]$. There is $\Delta_0$ such that $V^\ast_\Delta=\{v^\ast_\Delta\}$ is a singleton for $\Delta\ge\Delta_0$, and for every $S>2\max_j s_j$, $|v^\ast_\Delta-v_\infty|=O\{\Delta^2\exp(-\Delta^2/(2S))\}$ as $\Delta\to\infty$.
\item \emph{Small heteroscedasticity.} With $\bar s=(s_1+s_2)/2$, as $|s_1-s_2|\to0$,
\[
v_0=p s_1+(1-p)s_2+O(|s_1-s_2|^2),\qquad v_\infty=\frac{p^2s_1+(1-p)^2s_2}{p^2+(1-p)^2}+O(|s_1-s_2|^2),
\]
uniformly for $\bar s$ in compact subsets of $(0,\infty)$.
\end{enumerate}
\end{theorem}

\begin{proof}
We use $\partial_sg(0,s)=-\frac12(2\pi)^{-1/2}s^{-3/2}$.
(a) When $\Delta=0$, $\sum_kw_k=1$ gives $B(v)=\sum_jw_jg(0,s_j+v)$ and $C(v)=g(0,2v)$. Hence
\[
Q'(v)=(2\pi)^{-1/2}\Bigl\{\sum_jw_j(s_j+v)^{-3/2}-(2v)^{-3/2}\Bigr\}=(2\pi)^{-1/2}(2v)^{-3/2}\{H_w(v)-1\},
\]
which is negative for $v<v_w$ and positive for $v>v_w$.
(b) The difference $Q_\Delta-Q_\infty$ consists of the cross terms:
$2w_1w_2\{g(\Delta,s_1+s_2)-g(\Delta,s_1+v)-g(\Delta,s_2+v)+g(\Delta,2v)\}$. Since $\sup_{s>0}g(\Delta,s)=g(\Delta,\Delta^2)=(2\pi e)^{-1/2}\Delta^{-1}$ and $|t_1-t_2-t_3+t_4|\le2\max_i t_i$ for nonnegative $t_i$, \eqref{eq:unif} follows; $w_1w_2\le1/4$. The same computation as in (a), applied term by term, gives $Q_\infty'(v)=(2\pi)^{-1/2}(2v)^{-3/2}(w_1^2+w_2^2)\{H_{\bar w}(v)-1\}$, so $v_\infty$ is the unique minimizer and $Q_\infty$ is strictly monotone on either side of it. In particular $Q_\infty''(v_\infty)>0$.
\emph{Localization.} Let $U=(v_\infty-\epsilon,v_\infty+\epsilon)$ with $\epsilon>0$ small. As in Theorem~\ref{thm:l2exist}(a), $Q_\infty(v)\to\infty$ as $v\downarrow0$, and $Q_\infty(v)\to\lim_{v\to\infty}Q_\infty>Q_\infty(v_\infty)$ as $v\to\infty$. Hence $\gamma=\inf_{v\notin U}Q_\infty(v)-Q_\infty(v_\infty)>0$. By \eqref{eq:unif}, once $2/(\Delta\sqrt{2\pi e})<\gamma$, every global minimizer of $Q_\Delta$ lies in $U$.
\emph{Uniqueness and rate.} Take $\epsilon<v_\infty$. On $\bar U$, every cross term of $Q_\Delta-Q_\infty$ that depends on $v$ is of the form $g(\Delta,t)$ with $t_{\min}\le t\le t_{\max}$, where $t_{\min}=\min\{s_1,s_2,2(v_\infty-\epsilon)\}>0$ and $t_{\max}=\max(\max_js_j+v_\infty+\epsilon,\ 2v_\infty+2\epsilon)\le2\max_js_j+2\epsilon$, because $v_\infty\le\max_js_j$. Its first and second $v$-derivatives are $g(\Delta,t)$ times polynomials in $\Delta^2$ of degree one and two, respectively, with coefficients bounded for $t\in[t_{\min},t_{\max}]$, so
$\sup_{\bar U}\bigl(|Q_\Delta'-Q_\infty'|+|Q_\Delta''-Q_\infty''|\bigr)\le C(1+\Delta^4)\exp\{-\Delta^2/(2t_{\max})\}\to0$.
Choosing $\epsilon$ with $Q_\infty''\ge c>0$ on $\bar U$, $Q_\Delta$ is strictly convex on $U$ for large $\Delta$, so its global minimizer is unique. From $Q_\Delta'(v^\ast_\Delta)=0=Q_\infty'(v_\infty)$ and the mean value theorem, $|v^\ast_\Delta-v_\infty|\le c^{-1}\sup_{\bar U}|Q_\Delta'-Q_\infty'|$. The first derivative involves only one factor $\Delta^2$, which gives the stated rate for any $S>t_{\max}$; $\epsilon$ is arbitrary.
(c) Let $F(v,s_1,s_2)=H_\omega(v)-1$. At $s_1=s_2=v$ we have $F=0$, $\partial_vF=3/(4v)$ and $\partial_{s_j}F=-3\omega_j/(4v)$. By the implicit function theorem $\partial v_\omega/\partial s_j=\omega_j$ on the diagonal, and $v_\omega$ is a smooth function of $(s_1,s_2)$ near it. A first-order Taylor expansion about $(\bar s,\bar s)$ gives the claims with $\omega=w$ and $\omega=\bar w$.
\end{proof}

\begin{remark}\label{rem:weights}
The limits $v_0$ and $v_\infty$ are roots of the implicit equations $H_w(v)=1$ and $H_{\bar w}(v)=1$, not weighted averages; part (c) gives their first-order behaviour near the diagonal $s_1=s_2$, which has a transparent interpretation. With coincident means, the $L_2$-optimal common variance is, to first order, the mixture-weighted average of the component variances, which is also the variance of the scale mixture. With well-separated means it is, to first order, the average with weights proportional to $w_j^2$: the $L_2$ distance gives each component a weight proportional to the square of its mass, so the heavier component dominates more strongly than under the likelihood.
\end{remark}

\subsection{Running example and pathologies}\label{sec:patho}

\begin{figure}[t]
\centering
\includegraphics[width=\textwidth]{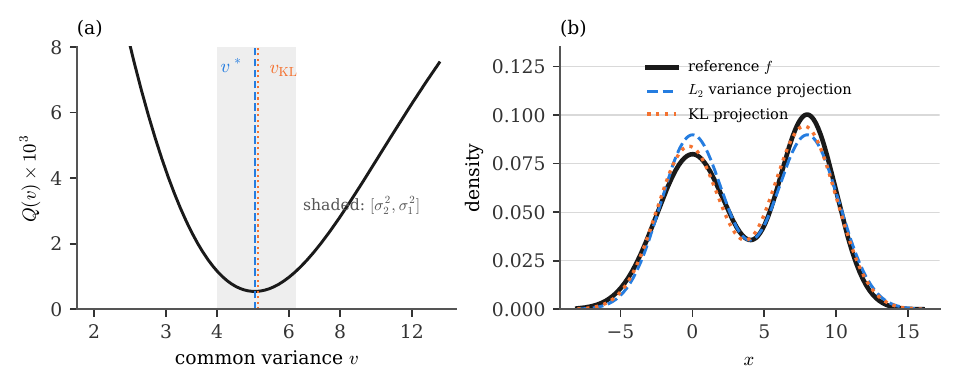}
\caption{Running example $0.5\,N(0,6.25)+0.5\,N(8,4)$. (a) $Q(v)$ in \eqref{eq:Q}, with the unique minimizer $v^\ast$ (dashed) and the common variance $v_{\mathrm{KL}}$ of the Kullback--Leibler projection of \S\ref{sec:klvsl2} (dotted); the shaded band is $[\sigma_2^2,\sigma_1^2]$. (b) The reference density, its $L_2$ variance projection (same weights and means, variance $v^\ast$), and its KL projection onto the homoscedastic family.}\label{fig:running}
\end{figure}

\begin{example}\label{ex:running}
Take $p=0.5$, $(\mu_1,\mu_2)=(0,8)$ and $(s_1,s_2)=(6.25,4)$, whose density is shown in Fig.~\ref{fig:running}(b). Numerically, $Q$ has a single local minimum, $v^\ast=4.9489$, with $Q(v^\ast)=5.456\times10^{-4}$; the separated-means limit gives $v_\infty=4.9688$, and the first-order approximation of Theorem~\ref{thm:regimes}(c) gives $(0.25\times6.25+0.25\times4)/0.5=5.125$; the variances differ too much here for the approximation to be accurate. On the grid of common standard deviations $\{2.0,2.1,\dots,2.5\}$, the closest point to $\sqrt{v^\ast}=2.2246$ is $2.2$, with $Q(4.84)=5.520\times10^{-4}$. The endpoints $v\in\{4,6.25\}$ both give $Q=1.167\times10^{-3}$, more than twice the minimum.
\end{example}

\begin{figure}[t]
\centering
\includegraphics[width=\textwidth]{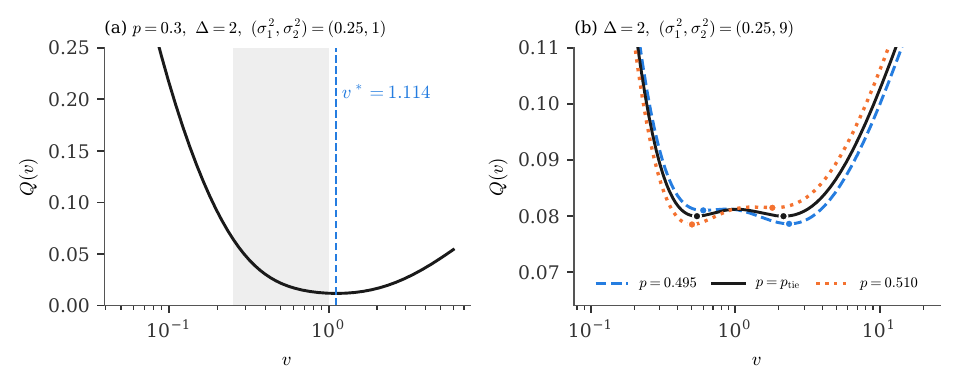}
\caption{(a) Example~\ref{ex:outside}: the unique minimizer lies above $\max_j s_j$ (shaded band $[s_1,s_2]$). (b) Example~\ref{ex:tie}: two local minima (dots) whose ordering reverses as $p$ crosses $p_{\mathrm{tie}}\approx0.5017018$.}\label{fig:patho}
\end{figure}

Outside the two regimes of Theorem~\ref{thm:regimes}, none of its conclusions survives. In the following examples we bracketed the negative-to-positive sign changes of the closed-form $Q'$ on a logarithmic grid of $20\,001$ points spanning $[e^{-6}\min_js_j,\,e^{6}\max_js_j]$ and refined the corresponding roots by Brent's method to absolute tolerance $10^{-14}$; see Fig.~\ref{fig:patho}. A grid search of this kind cannot by itself exclude critical points between neighbouring grid points or outside the grid. For the global statement of Example~\ref{ex:tie} we therefore give a separate computer-assisted argument (Proposition~\ref{prop:tie}).

\begin{example}[minimizer outside the variance range]\label{ex:outside}
For $p=0.3$, $\Delta=2$ and $(s_1,s_2)=(0.25,1)$, $Q$ has a unique local minimum, $v^\ast=1.1143>\max_js_j$, so the variance sandwich of Theorem~\ref{thm:regimes} fails. Heuristically, a common variance larger than both component variances fills the region between the overlapping components.
\end{example}

\begin{example}[competing minima and absence of a continuous selection]\label{ex:tie}
For $\Delta=2$ and $(s_1,s_2)=(0.25,9)$, $Q$ has two strict local minima for $p$ in a neighbourhood of $1/2$. At $p=0.495$ the global minimizer is $2.358$; at $p=0.510$ it is $0.501$. Numerically, the difference between the two local minimum values is strictly decreasing in $p$ and vanishes at $p_{\mathrm{tie}}\approx0.5017018$, where $v\approx0.54274$ and $v\approx2.15656$ are both global minimizers, with $Q\approx0.07994782$. Proposition~\ref{prop:tie} below shows that such a tie exists.
\end{example}

\begin{proposition}[computer-assisted]\label{prop:tie}
Let $\Delta=2$ and $(s_1,s_2)=(0.25,9)$. For every $p\in[0.495,0.510]$, $Q$ has exactly three critical points on $(0,\infty)$: strict local minima $v_L(p)<v_R(p)$ and a strict local maximum between them. The functions $v_L$, $v_R$ are continuous, and there is $p_{\mathrm{tie}}\in(0.495,0.510)$ with $V^\ast=\{v_L(p_{\mathrm{tie}}),v_R(p_{\mathrm{tie}})\}$.
\end{proposition}

\begin{proof}
Write $\tilde Q'=(2\pi)^{1/2}Q'$, a finite sum of terms $\partial_t g(d,t)$ evaluated at $t\in\{s_j+v,2v\}$, and similarly for $Q''$. For $v\ge10^4$, the substitution $u=1/v\in[0,10^{-4}]$ turns $v^{3/2}\tilde Q'(v)$ into an expression analytic in $u$ whose value at $u=0$ is $1-2^{-3/2}>0$; an interval enclosure over $u\in[0,10^{-4}]$ and $p\in[0.495,0.510]$ is positive. For $v\le10^{-3}$, $v^{3/2}\tilde Q'(v)$ is bounded above by $-\{p^2+(1-p)^2\}2^{-3/2}$ plus explicit terms of size at most $5\times10^{-3}$, hence is negative. On $[10^{-3},10^4]$ we split $[0.495,0.510]$ into $300$ subintervals and, for each, bisect $v$ adaptively until every box carries an interval enclosure showing $Q'>0$, $Q'<0$, $Q''>0$ or $Q''<0$. For every subinterval the resulting pattern is a run with $Q'<0$, a run with $Q''>0$, a run with $Q'>0$, a run with $Q''<0$, a run with $Q'<0$, a run with $Q''>0$ and a run with $Q'>0$, possibly followed by further runs with $Q''>0$ or $Q'>0$ only, on which $Q'>0$ persists. By monotonicity each run with a definite sign of $Q''$ that separates runs of opposite sign of $Q'$ contains exactly one zero of $Q'$, which gives the three critical points; $Q''\neq0$ at the minima, so $v_L$ and $v_R$ are continuous by the implicit function theorem. The difference $m(p)=Q(v_L(p))-Q(v_R(p))$ is therefore continuous, with $m(0.495)=+2.40\times10^{-3}$ and $m(0.510)=-2.98\times10^{-3}$; it vanishes at some $p_{\mathrm{tie}}$, where both minima are global. The enclosures are computed in double precision with outward padding of each operation rather than directed rounding, so this is a validated numerical computation, not a formal proof; the code is \texttt{certify\_example3.py}.
\end{proof}

For $p\in[0.495,0.510]$ all minimizers lie in the fixed compact interval $[10^{-3},10^4]$, so by Berge's maximum theorem the correspondence $p\mapsto V^\ast$ is upper hemicontinuous there. Proposition~\ref{prop:tie} shows that it is not lower hemicontinuous at $p_{\mathrm{tie}}$, and that no single-valued selection of $V^\ast$ is continuous on a neighbourhood of $p_{\mathrm{tie}}$: any such selection jumps between the two branches. A rule of the form ``choose the $L_2$-optimal common variance'' is therefore discontinuous in the reference parameters, and its plug-in estimator is unstable near such configurations.

\begin{figure}[t]
\centering
\includegraphics[width=0.72\textwidth]{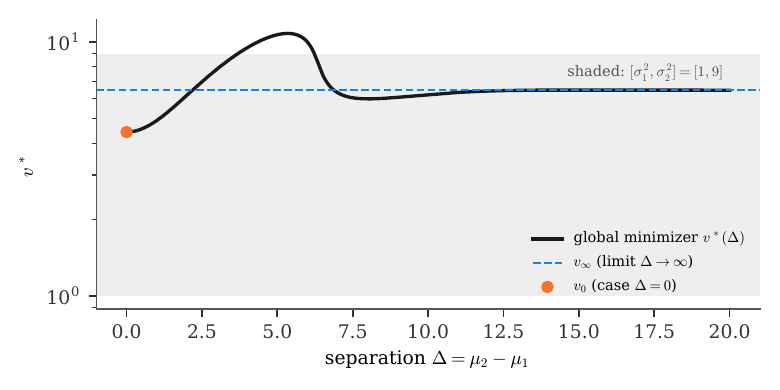}
\caption{Global minimizer $v^\ast(\Delta)$ of $Q$ for $p=0.3$, $(s_1,s_2)=(1,9)$, as a function of the separation of the means. The point and the dashed line are the two limits of Theorem~\ref{thm:regimes}.}\label{fig:path}
\end{figure}

Figure~\ref{fig:path} shows how the global minimizer moves between the two regimes of Theorem~\ref{thm:regimes} for $p=0.3$ and $(s_1,s_2)=(1,9)$. It starts at $v_0=4.427$, exceeds $\max_js_j=9$ for $\Delta$ between about $3.684$ and $6.228$ (the roots of $Q_\Delta'(9)=0$), reaching $10.82$ at $\Delta\approx5.34$, when the two components overlap partially, and then settles at $v_\infty=6.469$. The curve is computed on a grid of $801$ values of $\Delta$.

%=====================================================================
\section{\texorpdfstring{$L_2$}{L2} variance projection versus Kullback--Leibler projection}\label{sec:klvsl2}

The construction of \S\ref{sec:l2} freezes the weights and means. Fitting the homoscedastic model by maximum likelihood does not: the population log-likelihood is maximized at a KL projection $\eta^{\mathrm{KL}}$ (Proposition~\ref{prop:klproj}), in which all four parameters move. The two answers can be very different. The projections below were computed numerically from several starting values; they are the best maximizers found, not certified global ones.
\begin{itemize}[leftmargin=*]
\item For the running example, $\eta^{\mathrm{KL}}=(0.471,-0.253,7.785,5.028)$. The common variance is close to $v^\ast=4.949$, the means move by about $0.2$--$0.25$, and the weight of the right, narrower and taller component rises from $0.500$ to $0.529$ (Fig.~\ref{fig:running}).
\item For $0.4\,N(0,1)+0.6\,N(2.5,4)$, the frozen projection gives $v^\ast=3.331$, whereas $\eta^{\mathrm{KL}}=(0.718,0.522,3.987,1.868)$. The homoscedastic fit reassigns $72\%$ of the mass to a left component, moves the right mean by $1.5$, and its common variance is about half the frozen value. Its components no longer correspond to the generating ones. This agrees with the example of \citet{basford1985}, in which a misspecified homoscedastic fit distorts the estimated mixing proportions.
\end{itemize}
The comparison above changes two things at once: the discrepancy ($L_2$ or KL) and the set of free parameters (variance only, or all four). Table~\ref{tab:proj} separates them. In the separated case the four common variances lie within $3\%$ of each other. In the overlapping case, freeing the weights and means reduces the common variance by about half under $L_2$ and by about $40\%$ under KL, whereas changing the discrepancy with weights and means fixed moves it by about $10\%$. The main effect therefore comes from freeing the weights and means, not from the choice of discrepancy.

\begin{table}[t]
\centering
\caption{Common variance of four homoscedastic approximations: $L_2$ or KL discrepancy, with the weights and means fixed at their true values or free. Separated: $0.5\,N(0,6.25)+0.5\,N(8,4)$; overlapping: $0.4\,N(0,1)+0.6\,N(2.5,4)$. For the free projections, the second line gives the full parameter $(p,\mu_1,\mu_2,v)$.}\label{tab:proj}
\small
\begin{tabular}{lcccc}
\toprule
 & \multicolumn{2}{c}{Weights and means fixed} & \multicolumn{2}{c}{Weights and means free}\\
\cmidrule(lr){2-3}\cmidrule(lr){4-5}
Reference & $L_2$ & KL & $L_2$ & KL\\
\midrule
Separated & 4.949 & 5.063 & 4.933 & 5.028 \\
 &  &  & \scriptsize$(0.463,{-}0.116,7.900,4.933)$ & \scriptsize$(0.471,{-}0.253,7.785,5.028)$ \\
\addlinespace
Overlapping & 3.331 & 3.029 & 1.619 & 1.868 \\
 &  &  & \scriptsize$(0.677,0.318,3.584,1.619)$ & \scriptsize$(0.718,0.522,3.987,1.868)$ \\
 
\bottomrule
\end{tabular}
\end{table}

Theorem~\ref{thm:regimes}(b) concerns only the $L_2$ criterion with weights and means held fixed: for well-separated means, the frozen $L_2$ common variance is close to $v_\infty$. It does not by itself imply that other projections stay close to the generating parameters. In the first example they do; in the second, with overlap, the homoscedastic restriction changes what the components mean, so the restriction should be motivated by subject-matter considerations or checked against the data. When the data are homoscedastic with $\mu_1\neq\mu_2$ and $0<p<1$, the hypothesis $\sigma_1^2=\sigma_2^2$ is an interior point of the non-degenerate heteroscedastic family, where Proposition~\ref{prop:fisher} guarantees a non-singular information matrix. Because the global heteroscedastic maximizer does not exist, a likelihood-ratio check of $\sigma_1^2=\sigma_2^2$ must be based on a specified consistent local maximizer, for example the constrained maximizer of \citet{hathaway1985}; under the usual Cram\'er-type regularity conditions, which we do not verify here, the statistic then has the standard $\chi^2_1$ limit.

%=====================================================================
\section{Simulation study}\label{sec:sim}

All results below are produced by the code accompanying the paper (random seed $20260415$). Expectation--maximization \citep{dempster1977} was run from $S$ random starts per data set, with initial means at two distinct randomly chosen observations, both initial variances equal to the sample variance (with divisor $n$) and initial weight uniform on $(0.2,0.8)$. Iterations stopped when $|\ell_t-\ell_{t-1}|<10^{-10}(1+|\ell_t|)$ for successive log-likelihood values, or after $3000$ iterations; reaching the iteration limit is not flagged separately. A run was declared \emph{degenerate}, and discarded, as soon as a variance fell below $10^{-8}$ times the sample variance, a parameter became non-finite or the effective size of a component fell below $10^{-8}$. For the heteroscedastic model, the first condition is the numerical signature of the singularities of Theorem~\ref{thm:lik}(a). The reported estimate is the non-degenerate run with the largest log-likelihood, mapped to $\Theta_{\mathrm{can}}$; it is the best of the runs, not a certified global maximizer.

\paragraph{Study 1: correctly specified homoscedastic data.} Data were generated from $0.4\,N(0,1)+0.6\,N(\Delta,1)$ with $\Delta\in\{2,3,4\}$ and $n\in\{50,200\}$, with $500$ replications and $S=10$ starts, and both models were fitted from the same starts. Table~\ref{tab:sim1} reports the proportion of degenerate heteroscedastic runs, the proportion of selected heteroscedastic fits whose variance ratio exceeds $4$ (the true ratio is $1$), and root mean squared errors. No homoscedastic run was flagged as degenerate. This is consistent with Theorem~\ref{thm:lik}(b), which concerns the likelihood rather than the algorithm, but is not implied by it. Degeneracies of the heteroscedastic fit are rare with these starting values: in the first row, $3$ of $500$ replications lost all ten heteroscedastic starts. The selected heteroscedastic fit, however, frequently has spurious variance ratios when the components overlap (in the first row, $250$ of the $497$ retained fits; Monte Carlo standard error about $2.2$ percentage points), and its errors for the weight and means are up to about $2.6$ times those of the homoscedastic fit. The gap closes as separation and sample size grow. Both models have non-singular information at the truth (Proposition~\ref{prop:fisher}), so the differences reflect the finite-sample behaviour of the multistart fits rather than identifiability; the table does not address asymptotic relative efficiency.

\begin{table}[t]
\centering
\caption{Study 1. Degenerate runs among all heteroscedastic starts (Deg.), replications in which all ten starts were degenerate (All), selected heteroscedastic fits with $\max_j\hat\sigma_j^2/\min_j\hat\sigma_j^2>4$ among replications with at least one non-degenerate heteroscedastic run (Ratio), all in \%; and root mean squared errors, heteroscedastic / homoscedastic, each over the replications in which that model has a non-degenerate run. $500$ replications.}\label{tab:sim1}
\small
\begin{tabular}{rrrrrccc}
\toprule
$\Delta$ & $n$ & Deg. & All & Ratio & RMSE $\hat p$ & RMSE $\hat\mu_1$ & RMSE $\hat\mu_2$\\
\midrule
2 & 50 & 2.1 & 0.6 & 50.3 & 0.285 / 0.192 & 0.869 / 0.598 & 0.680 / 0.548 \\
2 & 200 & 0.2 & 0.0 & 34.4 & 0.283 / 0.110 & 0.730 / 0.310 & 0.518 / 0.254 \\
3 & 50 & 0.0 & 0.0 & 28.8 & 0.178 / 0.099 & 0.647 / 0.340 & 0.450 / 0.264 \\
3 & 200 & 0.0 & 0.0 & 2.8 & 0.088 / 0.045 & 0.320 / 0.152 & 0.210 / 0.125 \\
4 & 50 & 0.0 & 0.0 & 12.0 & 0.092 / 0.072 & 0.439 / 0.262 & 0.268 / 0.210 \\
4 & 200 & 0.0 & 0.0 & 0.0 & 0.039 / 0.037 & 0.136 / 0.119 & 0.115 / 0.105 \\
 
\bottomrule
\end{tabular}
\end{table}

\paragraph{Study 2: misspecified homoscedastic fit.} The homoscedastic model was fitted to data from the two heteroscedastic densities of \S\ref{sec:klvsl2}, with $n\in\{250,1000,4000\}$, $200$ replications and $S=8$ starts. The KL projections were computed by maximizing $\E\log f_h(X;\eta)$ with quadrature on a grid of $40\,001$ points and Nelder--Mead from six starting configurations (three distinct ones when $p=0.5$). Table~\ref{tab:sim2} shows that the multistart EM estimates concentrate near the computed $\eta^{\mathrm{KL}}$, with Monte Carlo standard deviations (divisor $200$) that decrease broadly in line with an $n^{-1/2}$ rate; three sample sizes cannot establish a rate. No run was flagged as degenerate in Study~2. The estimates do not concentrate around the true weights and means, nor around the frozen $L_2$ variance projection; in the overlapping case the latter is off by a factor of almost two in the variance.

\begin{table}[t]
\centering
\caption{Study 2. Monte Carlo mean (standard deviation) of the homoscedastic maximum likelihood estimator under heteroscedastic data, compared with the Kullback--Leibler projection and with the $L_2$ variance projection of \S\ref{sec:l2}, which keeps the true weights and means. $200$ replications.}\label{tab:sim2}
\small
\begin{tabular}{lcccc}
\toprule
 & $\hat p$ & $\hat\mu_1$ & $\hat\mu_2$ & $\hat v$\\
\midrule
\multicolumn{5}{l}{\emph{Reference density} $0.5\,N(0,6.25)+0.5\,N(8,4)$} \\
\quad $n=250$ & 0.474 (0.032) & $-$0.246 (0.255) & 7.761 (0.232) & 4.995 (0.557) \\
\quad $n=1000$ & 0.471 (0.019) & $-$0.257 (0.130) & 7.786 (0.114) & 5.040 (0.251) \\
\quad $n=4000$ & 0.470 (0.009) & $-$0.256 (0.058) & 7.783 (0.060) & 5.016 (0.135) \\
\quad KL projection $\eta^{\mathrm{KL}}$ & 0.471 & $-$0.253 & 7.785 & 5.028 \\
\quad $L_2$ variance projection & 0.500 & 0.000 & 8.000 & 4.949 \\
\addlinespace
\multicolumn{5}{l}{\emph{Reference density} $0.4\,N(0,1)+0.6\,N(2.5,4)$} \\
\quad $n=250$ & 0.730 (0.066) & 0.554 (0.233) & 4.112 (0.722) & 1.848 (0.407) \\
\quad $n=1000$ & 0.716 (0.027) & 0.509 (0.091) & 3.993 (0.159) & 1.844 (0.141) \\
\quad $n=4000$ & 0.718 (0.013) & 0.523 (0.041) & 3.994 (0.080) & 1.865 (0.069) \\
\quad KL projection $\eta^{\mathrm{KL}}$ & 0.718 & 0.522 & 3.987 & 1.868 \\
\quad $L_2$ variance projection & 0.400 & 0.000 & 2.500 & 3.331 \\
 
\bottomrule
\end{tabular}
\end{table}

%=====================================================================
\section{Discussion}\label{sec:disc}

Three different questions are often merged under the heading ``identifiability of the two-component Gaussian mixture''. The first, whether the distribution determines the parameter, has a complete answer: up to the label swap and off the explicit degenerate set of Theorem~\ref{thm:ident}, it does, and the lexicographic order on (mean, variance) gives a canonical parametrization. Ordering means alone does not. The second, whether the likelihood is well posed, is where heteroscedasticity matters: the likelihood is unbounded, and the homoscedastic restriction is one sharp remedy (Theorem~\ref{thm:lik}). The third, which homoscedastic model represents a heteroscedastic population, is a projection problem whose answer depends on the discrepancy and on which parameters are allowed to move. For the $L_2$ variance projection, Theorem~\ref{thm:regimes} guarantees uniqueness in two limiting regimes, with weights that change from the mixing proportions to their renormalized squares; other configurations can also have a unique minimizer (Example~\ref{ex:outside}), but uniqueness fails in general (Proposition~\ref{prop:tie}).

Several extensions are immediate. Lemma~\ref{lem:indep}, Theorem~\ref{thm:ident} with the lexicographic order, and Theorem~\ref{thm:lik} extend to $K$ components with the same proofs; for Theorem~\ref{thm:ident}, $\Theta_0$ is replaced by the parameters with pairwise distinct component parameters, and at repeated atoms only the sum of the corresponding weights is identified. For Theorem~\ref{thm:lik} the threshold becomes $K+1$ distinct values. The closed form of $Q$ extends to $K$ components and to joint $L_2$ projection over all homoscedastic parameters, which is the population target of the $L_2E$ estimator of \citet{scott2001}; the existence and regularity of that projection are not addressed here. In Bayesian analysis, the symmetry of the likelihood carries over to the posterior under an exchangeable prior, whereas a non-exchangeable prior can break it. Label switching in the posterior is handled by relabelling or loss-based methods \citep{celeux2000,stephens2000,jasra2005}; the canonical set $\Theta_{\mathrm{can}}$ is a natural target for such relabelling. Finally, Proposition~\ref{prop:tie} implies that confidence statements about an ``optimal common variance'' must account for possible non-uniqueness. A characterization of the parameter region in which $Q$ is unimodal remains an open problem.

\section*{Code and data availability}
Python code reproducing every number, table and figure is distributed as ancillary files with this article. The files are \texttt{gm2.py} (core routines), \texttt{check\_theory.py} (numerical checks of the statements in \S\S\ref{sec:l2}--\ref{sec:klvsl2}), \texttt{certify\_example3.py} (the interval-arithmetic computation in the proof of Proposition~\ref{prop:tie}), \texttt{simulate.py} (Tables~\ref{tab:sim1} and~\ref{tab:sim2}), \texttt{projections.py} (Table~\ref{tab:proj}), \texttt{make\_tables.py} and \texttt{figures.py}. The tables are included in the manuscript from files generated by these scripts. No external data are used.

\end{document}